\documentclass[twocolumn]{aastex701}

\usepackage{amsmath}
\usepackage{textcomp}
\usepackage{placeins}

\graphicspath{{./}}

\shorttitle{A hot-dust clock for quasar host evolution}
\shortauthors{Wu et al.}

\begin{document}

\title{A hot-dust clock reveals host-galaxy evolution driven by quasar feedback}

\author[gname=Liang,sname=Wu]{Liang Wu}
\affiliation{Department of Optoelectronic Engineering, College of Mechanical and Electrical Engineering, Chizhou University, Chizhou, Anhui 247000, China}
\affiliation{Department of Astronomy, School of Astronomy and Space Science, University of Science and Technology of China, Hefei, Anhui 230026, China}
\email[show]{wul@mail.ustc.edu.cn}

\author[gname=Jun-Xian,sname=Wang]{Jun-Xian Wang}
\affiliation{Department of Astronomy, School of Astronomy and Space Science, University of Science and Technology of China, Hefei, Anhui 230026, China}
\affiliation{College of Physics, Guizhou University, Guiyang, Guizhou 550025, China}
\email[show]{jxw@ustc.edu.cn}

\author[gname=Jia-Lai,sname=Kang]{Jia-Lai Kang}
\affiliation{Department of Astronomy, School of Astronomy and Space Science, University of Science and Technology of China, Hefei, Anhui 230026, China}
\email{}

\author[gname={Luis C.},sname=Ho]{Luis C. Ho}
\affiliation{Kavli Institute for Astronomy and Astrophysics, Peking University, Beijing 100871, China}
\affiliation{Department of Astronomy, School of Physics, Peking University, Beijing 100871, China}
\email{}

\author[gname=Jun-Feng,sname=Wang]{Jun-Feng Wang}
\affiliation{Department of Astronomy, Xiamen University, Xiamen 361005, China}
\email{}

\author[gname=Zhi-Cheng,sname=He]{Zhi-Cheng He}
\affiliation{Department of Astronomy, School of Astronomy and Space Science, University of Science and Technology of China, Hefei, Anhui 230026, China}
\email{}

\correspondingauthor{Liang Wu, Jun-Xian Wang}

\begin{abstract}
Quasar feedback is widely invoked to regulate galaxy evolution, yet its causal role in driving quasar-host evolution has remained difficult to establish observationally. Here we introduce a hot-dust clock that orders unobscured quasars by their circumnuclear hot-dust covering factor, establishing the continuous evolutionary coordinate needed to trace the progressive response of their host galaxies to long-term quasar activity. Along this sequence, constructed from a large sample of luminous quasars drawn from SDSS and DESI, we find a systematic decline in the far-infrared-traced star formation rate. Crucially, the effective dust attenuation in star-forming regions, inferred from the discrepancy between FIR- and [O~{\sc ii}]-based SFRs, declines markedly, falling increasingly below the level expected for normal galaxies at the same SFR. Although common-gas regulation or secular gas consumption may contribute to the decline in star formation along the sequence, neither can explain the growing attenuation deficit, because both should preserve the normal relation between star-formation rate and dust attenuation. This deficit is most naturally explained by quasar feedback progressively removing or destroying dust associated with star-forming regions. The coherent evolution of independently measured host properties, in turn, supports the hot-dust covering factor as a statistical evolutionary coordinate, opening a route to mapping the multiphase response of quasar hosts. Together, our results provide direct evidence that quasar feedback drives the long-term evolution of quasar host galaxies.

\end{abstract}

\keywords{\uat{Quasars}{1319} --- \uat{AGN host galaxies}{2017} --- \uat{Galaxy evolution}{594} --- \uat{Star formation}{1569} --- \uat{Interstellar dust extinction}{837} --- \uat{Dust continuum emission}{412}}

\section{Introduction}\label{sec:intro}

\linenumbers

The growth of supermassive black holes is intertwined with the evolution of their host galaxies \citep{KormendyHo2013,Heckman2014}. During the luminous quasar phase, black holes release enormous amounts of radiative and mechanical energy into the interstellar medium of their host galaxies, making quasar feedback a central ingredient in models of massive-galaxy evolution \citep{SilkRees1998,DiMatteo2005,Hopkins2006}. Powerful quasar-driven outflows have been observed across multiple gas phases and are widely believed to suppress star formation by removing, heating, or disrupting the cold gas reservoir of their host galaxies \citep{Feruglio2010,Cano-Diaz2012,Fabian2012,Cicone2014,Veilleux2020,Belli2024,Liu2026}. Yet establishing the causal role of quasar feedback in host-galaxy evolution has remained a major observational challenge \citep{Harrison2017,Harrison2024Galax..12...17H}. A principal obstacle is that quasar luminosity and Eddington ratio trace an instantaneous accretion state that can vary much faster than the interstellar medium and star formation can respond. Establishing causality therefore requires an observational coordinate that traces quasar evolution over the longer timescales on which feedback can reshape the host galaxy.

In the canonical evolutionary picture, obscured quasars precede unobscured type~1 quasars \citep{1988ApJ...325...74S,Hopkins2006,AlexanderHickox2012,Hickox2018ARA&A..56..625H}. This scenario has commonly been tested by comparing their host-galaxy properties, particularly their star-formation rates \citep{Chen2015ApJ...802...50C,Zakamska2016MNRAS.455.4191Z,Shangguan2019ApJ...873...90S,Chen2022}. Although obscured quasars often exhibit enhanced star formation, obscuration complicates measurements of intrinsic quasar luminosity and black-hole mass, making it difficult to construct well-matched samples and interpret their differences unambiguously. Moreover, such comparisons provide only discrete snapshots, while line-of-sight obscuration reflects a particular viewing direction rather than the global circumnuclear dust distribution \citep{2015ARA&A..53..365N}. Obscuration class therefore cannot provide a continuous evolutionary ordering of quasars.

In this work we introduce the covering factor of circumnuclear hot dust as a statistical evolutionary clock (Section~\ref{sec:clock}) that continuously orders a large sample of luminous unobscured quasars drawn from the Sloan Digital Sky Survey (SDSS) and the Dark Energy Spectroscopic Instrument (DESI) (Appendix~\ref{sec:sample}). Their unobscured view permits reliable measurements of intrinsic luminosity and black-hole mass, allowing us to construct the hot-dust sequence while controlling for redshift, luminosity and black-hole mass (Appendix~\ref{sec:sed}). We then measure host-galaxy star formation with two complementary indicators ([O\,{\sc ii}]~$\lambda3727$ and FIR luminosity, Appendices~\ref{sec:oii} and~\ref{sec:fir}), and use the discrepancy between their inferred SFRs to estimate the effective dust attenuation in star-forming regions. We find that both FIR-traced SFR and dust attenuation of star-forming regions evolve significantly along this sequence (Section~\ref{sec:results}). The resulting coherent host-galaxy evolution, robust against a range of rigorous tests (Appendix~\ref{sec:robustness}), reveals a distinct evolutionary pathway for quasar hosts, in which sustained quasar activity drives host-galaxy evolution (Section~\ref{sec:discussion}).

\section{A hot-dust clock for quasars}\label{sec:clock}
\begin{figure*}[t]
    \centering
    \includegraphics[width=0.75\textwidth]{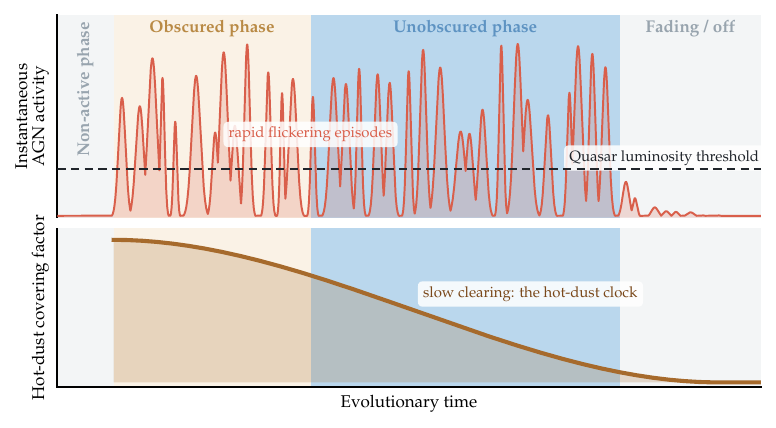}
    \caption{\textbf{Schematic illustration of the hot-dust evolutionary clock.}
    Quasar evolution proceeds from a non-active phase through obscured and unobscured phases before the nucleus fades or switches off, as indicated by the shaded regions.
	Top: instantaneous active galactic nucleus (AGN) activity fluctuates rapidly on short accretion timescales; the dashed line marks the nominal quasar luminosity threshold.
	Bottom: the hot-dust covering factor evolves more gradually, declining as the circumnuclear dusty reservoir is cleared or depleted. This slower evolution provides a statistical clock for ordering quasars within the unobscured phase.
	The horizontal axis represents schematic evolutionary time rather than a calibrated age for an individual quasar.}
    \label{fig:conceptual_hot_dust_clock}
\end{figure*}

The covering factor of circumnuclear hot dust is an emission-based proxy for the fraction of accretion-disk radiation intercepted and reradiated by dust, and reflects the amount and geometry of the circumnuclear gas and dust reservoir \citep{Calderone2012,Stalevski2016,Toba2014,2007A&A...468..979M,2013ApJ...777...86L}. This reservoir also mediates how radiation and outflows from the central engine propagate into and couple with the host interstellar medium. Progressive depletion of this reservoir through black-hole accretion and quasar feedback is expected to reduce the covering factor over the quasar lifetime \citep{Fabian2009,Ricci2017}. This expected decline provides the physical basis for the hot-dust clock (Figure~\ref{fig:conceptual_hot_dust_clock}).

The unobscured quasar phase is expected to last of order $10^{7}$ yr \citep{Hopkins2006}, substantially longer than the $\sim10^{4}$--$10^{5}$ yr duration of individual accretion episodes inferred from quasar flickering \citep{Schawinski2015}. A single evolutionary cycle can therefore encompass many short-lived accretion episodes superposed on the slower evolution of a common circumnuclear reservoir. Luminosity and Eddington ratio primarily trace these rapid fluctuations and are consequently poor indicators of long-term evolutionary stage \citep{2012A&A...545A..45R,Hickox2014,Stanley2015}. By responding to the more slowly evolving reservoir, the hot-dust covering factor can instead retain a cumulative record across multiple accretion episodes.

{We measured the circumnuclear hot-dust covering factor (CF$_{\rm hot\mbox{-}dust}$$\,=L_{\rm dust(1\text{--}3~\mu{\rm m})}/L_{5100}$) -- the near-infrared dust emission relative to the intrinsic accretion luminosity -- from optical-to-infrared spectral energy distributions (SEDs) for a large sample of luminous broad-line quasars (Appendix~\ref{sec:sed}). We removed the mean trends of hot-dust covering factor with redshift, luminosity and black-hole mass, and ordered the quasars by the remaining variation. The resulting sequence is closely matched in these properties (Appendix~\ref{sec:sed}), with decreasing covering factor marking progressively later relative stages of hot-dust evolution rather than an absolute age. Because CF$_{\rm hot\mbox{-}dust}$ requires a direct view of the accretion disk, the clock applies only to the unobscured phase in Figure~\ref{fig:conceptual_hot_dust_clock}; obscured AGN, including the Compton-thick sources that may make up a large fraction of local AGN \citep[e.g.,][]{2025ApJ...978..118B}, are not sampled.}

\section{Host evolution along the hot-dust sequence}\label{sec:results}

\begin{figure}[t]
    \centering
    \includegraphics[width=\columnwidth]{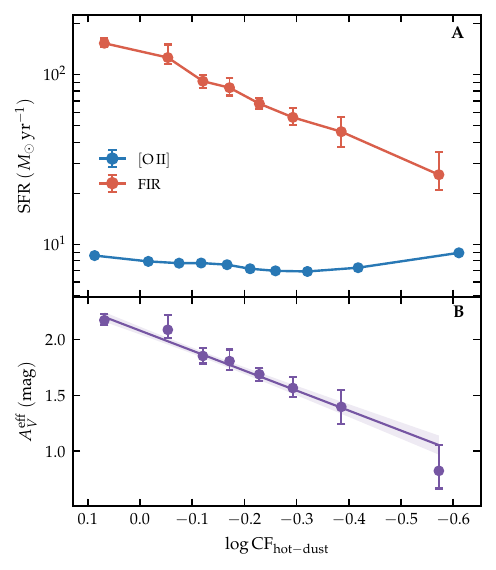}
    \caption{\textbf{Star formation and host attenuation along the hot-dust sequence.}
    (\textbf{A}) SFRs independently inferred from [O\,{\sc ii}] emission (blue circles) and redshift-adjusted FIR emission (red circles), plotted against the median $\log{\rm CF}_{\rm hot\mbox{-}dust}$ of each bin. Evolution proceeds from left to right.
	(\textbf{B}) Effective visual attenuation of the star-forming regions, $A_V^{\rm eff}$, inferred from the ratio of the FIR- and [O\,{\sc ii}]-based SFRs (Section~\ref{sec:aveff}).
    Error bars here and throughout denote the 16th--84th percentile intervals.}
    \label{fig:host_response}
\end{figure}

{We traced host-galaxy star formation along the hot-dust sequence using two complementary indicators. We measured dust-sensitive [O\,{\sc ii}] emission from composite optical spectra after correcting for the AGN contribution \citep{Wu2026}, and attenuation-insensitive far-infrared emission from stacked Herschel observations after separating AGN-heated from star-forming dust (Appendix~\ref{sec:oii} and \ref{sec:fir}).}

The two star-formation tracers show strikingly different behavior along the hot-dust sequence (Figure~\ref{fig:host_response}A). The far-infrared estimate declines by a factor of $\sim6$, whereas the [O\,{\sc ii}]-based estimate varies only weakly, dipping slightly before rising in the lowest-covering-factor bins. The far-infrared luminosities correspond to SFRs of tens to hundreds of solar masses per year, indicating that the quasar hosts remain actively star-forming throughout the sequence. The [O\,{\sc ii}]-based estimates, however, are systematically lower than their far-infrared counterparts (Figure~\ref{fig:host_response}). In normal star-forming galaxies, such a discrepancy between optical nebular-line and infrared star-formation indicators is primarily attributed to dust attenuation \citep{2009ApJ...703.1672K}.
Assuming that the same interpretation applies to our quasar hosts, we use the ratio of the far-infrared and [O\,{\sc ii}]-based star-formation rates to define an effective visual attenuation, $A_V^{\rm eff}$ (Section~\ref{sec:aveff}), which is intended as an integrated measure of obscuration.

\subsection{Effective visual attenuation of star-forming regions along the hot-dust sequence}\label{sec:aveff}

In Figure~\ref{fig:host_response} we compared the redshift-adjusted FIR-based SFRs with the [O~{\sc ii}]-based SFRs along the hot-dust sequence, and derived the effective host attenuation. Because the two indicators were measured from different samples, their bins have different median $\log {\rm CF}_{\rm hot\mbox{-}dust}$ values. We therefore linearly interpolated the {$\log {\rm SFR}_{[{\rm O\,II}]}$--$\log {\rm CF}_{\rm hot\mbox{-}dust}$} relation at the median $\log {\rm CF}_{\rm hot\mbox{-}dust}$ of each FIR bin to obtain the corresponding [O~{\sc ii}]-based SFR.

We then defined the effective visual attenuation from the discrepancy between the two star-formation indicators as
\begin{equation}
 A_V^{\rm eff}=\frac{R_V}{k(\lambda_{[{\rm O\,II}]})}\times2.5\log_{10}\left(
 \frac{{\rm SFR}_{\rm FIR}}{{\rm SFR}_{[{\rm O\,II}]}}\right),
 \label{eq:aoii}
\end{equation}
adopting the \citet{Calzetti2000} attenuation curve with $\lambda_{[{\rm O\,II}]}=0.3727\,\mu{\rm m}$ and $R_V/k(\lambda_{[{\rm O\,II}]})=4.05/5.86=0.69$. Uncertainties from both SFR indicators were propagated through the interpolation and ratio. We quantified the evolution of $A_V^{\rm eff}$ along the hot-dust sequence using an inverse-variance-weighted linear fit against $\log {\rm CF}_{\rm hot\mbox{-}dust}$, yielding slope {$1.79\pm0.18$} and intercept {$2.080\pm0.035$}.

\subsection{Comparison with the normal-galaxy attenuation relation}\label{sec:garnbest}

\begin{figure*}[t]
    \centering
    \includegraphics[width=0.6\textwidth]{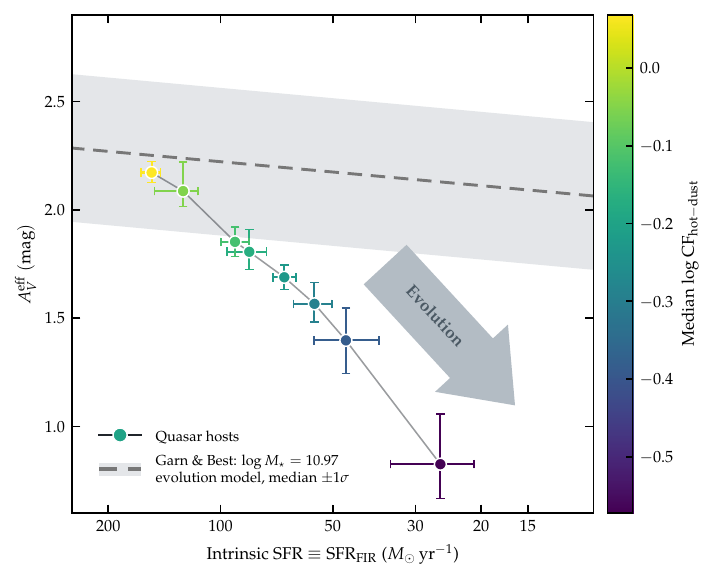}
    \caption{\textbf{Quasar hosts evolve away from the normal SFR--attenuation relation.}
    Effective visual attenuation, $A_V^{\rm eff}$, versus FIR-based SFR along the hot-dust sequence (colored circles). The arrow indicates the proposed direction of evolution from high to low hot-dust covering factor. The dashed line shows the normal-galaxy relation \citep{GarnBest2010} evaluated at the evolution-adjusted reference mass $\log(M_\star/M_\odot)=10.97$ (Section~\ref{sec:garnbest}). The gray band denotes its $1\sigma$ residual scatter at fixed stellar mass.
    }
    \label{fig:aoii_sfr_mass_matched}
\end{figure*}

The inferred effective visual attenuation, $A_V^{\rm eff}$, decreases approximately linearly along the hot-dust sequence (Figure~\ref{fig:host_response}B), revealing a smooth decline in host-galaxy attenuation. We compare this trend with the empirical $A_V$--SFR relation of normal star-forming galaxies \citep{GarnBest2010}, evaluated at the characteristic host stellar mass inferred from the black-hole--galaxy scaling relation (Section~\ref{sec:garnbest}). The similar $M_{\rm BH}$ across the sequence implies an approximately constant reference stellar mass, while the limited redshift evolution of the relevant attenuation relations supports using the local relation as an approximate baseline \citep{Momcheva2013,Shapley2022} (Section~\ref{sec:garnbest}).

The reference attenuation sequence in Figure~\ref{fig:aoii_sfr_mass_matched} combines the local stellar-mass attenuation relation of \citet{GarnBest2010} with their weak empirical residual dependence on SFR:
\begin{equation}
 \begin{split}
 A_{{\rm H}\alpha}={}&0.91+0.77\mu+0.11\mu^{2}-0.087\mu^{3}\\
 &-0.09+0.13\log {\rm SFR},
 \end{split}
 \label{eq:garnbest}
\end{equation}
where $\mu=\log(M_\star/10^{10}\,M_\odot)$, SFR is in $M_\odot\,{\rm yr}^{-1}$, and the residual scatter in $A_{{\rm H}\alpha}$ is 0.28~mag. \citet{Momcheva2013} found that the attenuation--stellar-mass and attenuation--SFR relations at $z=0.8$ are broadly consistent with their local counterparts, while \citet{Shapley2022} found little evolution in the attenuation--stellar-mass relation out to $z\sim2.3$. Together with the weak SFR dependence in Equation~(\ref{eq:garnbest}), these findings support using the local Garn--Best relation as an approximate reference at the redshifts studied here.

To estimate the characteristic stellar mass of our quasar hosts, we started from the median $\log(M_{\rm BH}/M_\odot)=8.9$ of the [O~{\sc ii}] sample. The local Kormendy--Ho relation \citep{KormendyHo2013}, assuming $B/T=1$, gives $\log(M_{\star,0}/M_\odot)=11.18$. We then accounted for positive evolution in the black-hole-to-stellar-mass ratio using $\Delta\log M_{\rm BH}=\gamma_\star\log(1+z)$, with $\gamma_\star=0.74$ motivated by the Kormendy--Ho-anchored analysis of \citet{Ding2020} \citep[see also][]{Merloni2010}. This gives $\log M_\star(z)=\log M_{\star,0}-\gamma_\star\log(1+z)/1.16$, 
and hence $\log(M_\star/M_\odot)=10.97$ at the sample median redshift, $z=1.16$. 

At this characteristic host mass, we evaluated Equation~(\ref{eq:garnbest}) over the observed SFR range to construct the reference attenuation sequence. Because our SFRs assume a Salpeter IMF \citep{Kennicutt1998}, whereas Garn and Best adopted a Kroupa IMF, we {converted our SFRs using ${\rm SFR}_{\rm Kroupa}=0.66\,{\rm SFR}_{\rm Salpeter}$ \citep{Rieke2009}}. We then converted $A_{{\rm H}\alpha}$ and its 0.28-mag residual scatter to $A_V$ using $R_V/k(0.6563 \,\mu{\rm m})=4.05/3.31=1.22$ \citep{Calzetti2000}. Relative to adopting the unevolved local black-hole--stellar-mass relation, the redshift-evolution correction lowers the resulting reference $A_V$ by 0.18~mag.

\vspace{0.5\baselineskip}

The highest-covering-factor hosts are consistent with the empirical $A_V$--SFR relation, whereas the attenuation deficit increases toward lower covering factors along the hot-dust sequence (Figure~\ref{fig:aoii_sfr_mass_matched}). Over the SFR range probed here, the normal-galaxy relation is nearly flat, corresponding to an expected change in $A_V$ of only $\sim0.1$ mag; moreover, the intrinsic dispersion in $A_V$ at fixed SFR (and mass) is relatively small. By contrast, the deficit relative to the mass-matched expectation reaches $\sim1.3$ mag at the lowest hot-dust covering factors. Thus, the observed attenuation evolution is far stronger than expected from the accompanying change in star formation alone.

\section{A distinct pathway for quasar hosts}\label{sec:discussion}

The growing offset from the normal-galaxy relation shows that quasar hosts do not follow the same dust--star-formation trajectory as normal star-forming galaxies, but instead evolve along a distinct pathway. This departure helps distinguish among otherwise degenerate interpretations of the declining star formation, including changes in gas supply, secular evolution, and quasar feedback.

A key difficulty in demonstrating that quasar feedback drives host-galaxy evolution is reverse causality: correlations between quasar and host-galaxy properties can arise because more gas-rich hosts simultaneously sustain stronger star formation and more readily fuel luminous quasar activity \citep[e.g.][]{Hopkins2006,Hickox2014,2019MNRAS.484.4360A,2020ApJ...899..112S}, rather than because of feedback from the active nucleus on the host. In the present study, reverse causality would imply that the hot-dust sequence primarily reflects differences in a common cold-gas reservoir rather than temporal evolution. In this feeding-regulated picture, the causal direction runs from the host galaxy to the nucleus: a larger reservoir supports both stronger star formation and more sustained black-hole feeding, allowing a prominent circumnuclear hot-dust component to persist for longer and prolonging the system's residence at the high-covering-factor end of the sequence. The correlation between star formation and hot-dust covering factor could thus arise because both respond to the same underlying reservoir, without the sequence tracing evolutionary time. Moreover, as this reservoir is depleted within an individual system, star formation, nuclear feeding and hot-dust covering factor could decline together, further mimicking an evolutionary sequence. This scenario, however, does not naturally explain the growing attenuation deficit. If the observed changes were governed primarily by gas availability, star formation and dust attenuation should remain broadly consistent with the relation followed by normal star-forming galaxies rather than diverge systematically from it.

A second possibility is that the hot-dust sequence traces genuine temporal evolution, but that the associated host-galaxy changes arise primarily from secular evolution rather than from quasar feedback. In this picture, gradual consumption of the cold interstellar medium lowers the star-formation rate, while the dust content and attenuation evolve through the normal processes of dust production, destruction, and redistribution within the interstellar medium \citep[e.g.][]{2018ARA&A..56..673G,2020ARA&A..58..529S}. The hot-dust covering factor and host properties could therefore decline together with time without requiring a causal influence from the quasar. Such evolution, however, should leave the hosts broadly consistent with the empirical attenuation--SFR relation followed by normal star-forming galaxies. The progressively increasing departure from this relation therefore argues against secular evolution alone as the origin of the observed dust--star-formation evolution. This interpretation is further disfavored by the relatively long timescales expected for secular depletion of the cold interstellar medium \citep[e.g.][]{2010MNRAS.407.2091G,2020ARA&A..58..157T}, making it difficult to account for the pronounced host evolution traced along the hot-dust sequence.

The observations are most naturally explained by a feedback-driven evolutionary picture, in which the hot-dust sequence traces genuine temporal evolution and quasar feedback drives the associated host-galaxy changes. In this picture, the sequence records the cumulative impact of radiative and mechanical feedback on both the circumnuclear environment and the host galaxy. Such feedback can disperse, destroy, or redistribute dust \citep[e.g.][]{2015MNRAS.451...93I,2020ApJ...892..149T,2021ApJ...922...47G}, reducing both the circumnuclear hot-dust covering factor and the dust associated with star-forming regions. Because these processes can reduce dust attenuation without requiring a commensurate decline in the instantaneous star-formation rate, they naturally drive the hosts progressively away from the empirical attenuation--star-formation relation followed by normal star-forming galaxies.

The substantial decline in far-infrared luminosity along the hot-dust sequence therefore cannot be attributed entirely to a reduction in the intrinsic star-formation rate; part of the decline may instead reflect a decrease in dust mass, with the accompanying reduction in attenuation consistent with star-forming regions becoming progressively less embedded and more exposed \citep[cf.][]{2000ApJ...539..718C}. Conversely, if the intrinsic star-formation rate remained unchanged and the full far-infrared decline were driven by dust removal, the associated reduction in attenuation would produce a strong monotonic increase in the observed [O\,{\sc ii}] luminosity. Instead, the [O\,{\sc ii}] luminosity decreases slightly before showing only a modest rise toward the lowest hot-dust covering factors. These two observables therefore require both intrinsic star formation and dust attenuation to evolve along the hot-dust sequence.

To disentangle these coupled effects and quantify the relative evolution of intrinsic star formation and attenuation, we use the simple model described in Appendix~\ref{sec:robustness}, in which the effective attenuation is taken to be proportional to the absorbing dust column density, the far-infrared luminosity depends on both the intrinsic star-formation rate and this dust column, and the observed [O\,{\sc ii}] luminosity is determined by the intrinsic star-formation rate after attenuation. The joint constraints from the two observables yield a coherent solution in which both the intrinsic star-formation rate and effective attenuation decline systematically along the hot-dust sequence. This solution also preserves the progressively increasing departure from the normal-galaxy attenuation--SFR relation (Figure~\ref{fig:property_evolution}A).

Taken together, we find that quasar hosts evolve toward lower intrinsic star formation and weaker host-galaxy attenuation along the hot-dust sequence. More importantly, they begin near the normal-galaxy attenuation--SFR relation but develop a growing deficit as quasar evolution proceeds, with most of the sequence lying below this relation.
Any coupling between hot-dust covering factor and residual host-galaxy attenuation at fixed SFR---for example, if viewing angle affects both the inferred hot-dust covering factor and host attenuation \citep[e.g.][]{2017ApJ...851...90B}---could in principle generate a correlation between the two quantities, but would not naturally produce the systematic offset of the quasar population from the normal SFR--attenuation relation.
This population-wide departure, rather than a correlation between host and nuclear properties alone, provides the clearest evidence for a causal impact of long-term quasar activity on the host interstellar medium. The marked attenuation decline indicates the loss of a large fraction of the dusty material associated with star-forming regions. The FIR luminosity and fitted dust model yield an order-of-magnitude estimate of $M_{\rm dust}\sim10^8~M_\odot$ at the high-covering-factor end. Even complete removal of this reservoir would require only $\sim10\text{--}100$~Myr at the molecular-gas outflow rates observed in luminous AGN hosts \citep{Cicone2014,2017A&A...601A.143F}, adopting a characteristic gas-to-dust ratio of approximately 100 for metal-rich galaxies \citep{RemyRuyer2014}. The proposed sequence is therefore physically achievable on plausible quasar evolutionary timescales. Dust destruction \citep[e.g.][]{1979ApJ...231..438D,2020ApJ...892..149T,2020MNRAS.494.1143B}, or the preferential expulsion of dust-rich gas by radiation pressure \citep[e.g.][]{IshibashiFabian2016}, could shorten this timescale further, while the continued propagation of galaxy-scale outflows after individual luminous accretion episodes \citep[e.g.][]{Zubovas2023} implies that the inferred timescale represents elapsed evolutionary time, including intervals of weak or inactive accretion, rather than the cumulative duration of luminous accretion alone.

Although the growing attenuation deficit provides evidence that quasar feedback affects the dusty interstellar medium, the concurrent decline in intrinsic star formation does not by itself establish that feedback has suppressed the star-formation rate. It may instead partly or entirely reflect changes in gas supply, which regulates both host star formation and black-hole accretion.
The dust evolution may therefore mark an early stage of a broader quenching process, in which disruption or removal of dusty star-forming material precedes the full response of star formation. Measurements of the molecular-gas reservoir along the same sequence will test this picture and reveal how quasar feedback progresses from dust to gas. More broadly, this framework provides a common evolutionary coordinate for mapping the multiphase response of quasar host galaxies to long-term nuclear activity.

\section{Summary}\label{sec:summary}

We have introduced the covering factor of circumnuclear hot dust as a statistical evolutionary clock for unobscured quasars and used it to trace the response of their host galaxies. Our main results are as follows.
\begin{enumerate}
\item We measured ${\rm CF}_{\rm hot\mbox{-}dust}$ from optical--infrared SED decompositions of luminous ($\log(L_{\rm bol}/{\rm erg\,s^{-1}})>46$) broad-line quasars from SDSS DR16Q and DESI DR1. The [O\,{\sc ii}] analysis includes 25,886 quasars at $0.8<z<1.3$, while the FIR analysis includes 3,983 quasars at $0.36<z<2.0$ in the H-ATLAS fields. After removing the mean dependences on luminosity, redshift, and black-hole mass, we ranked the quasars to construct a sequence whose bins are closely matched in these properties (Appendix~\ref{sec:sed}).
\item Along this sequence, the FIR-based SFR declines by a factor of $\sim6$, whereas the [O\,{\sc ii}]-based SFR varies only weakly. The hosts remain actively star-forming throughout, with FIR-based SFRs of tens to hundreds of $M_\odot\,{\rm yr}^{-1}$ (Section~\ref{sec:results}).
\item The effective visual attenuation of star-forming regions, $A_V^{\rm eff}$, inferred from the ratio of the two SFR indicators, decreases approximately linearly with $\log{\rm CF}_{\rm hot\mbox{-}dust}$, with a slope of $1.79\pm0.18$ (Section~\ref{sec:aveff}).
\item The highest-covering-factor hosts are consistent with the normal-galaxy $A_V$--SFR relation evaluated at $\log(M_\star/M_\odot)=10.97$, but the attenuation deficit grows to $\sim1.3$~mag at the lowest covering factors, whereas the normal relation predicts a change of only $\sim0.1$~mag over the probed SFR range (Section~\ref{sec:results}).
\item Neither a common gas reservoir that regulates both star formation and black-hole feeding nor secular gas consumption naturally explains the growing attenuation deficit, because both should preserve the normal relation. The deficit is most naturally explained by quasar feedback progressively removing or destroying dust associated with star-forming regions (Section~\ref{sec:discussion}).
\item The coherent evolution of independently measured host properties along the sequence supports the hot-dust covering factor as a statistical evolutionary coordinate for unobscured quasars (Sections~\ref{sec:results} and \ref{sec:discussion}).
\end{enumerate}

\section*{Data availability}
All observational data used in this work are publicly available. The SDSS DR16 quasar catalog \citep{Lyke2020} and spectra are available from the SDSS archive, and the quasar properties of \citet{WuShen2022} from the accompanying catalog release. The DESI DR1 spectra and the AGN/Galaxy Classification value-added catalog \citep{DESI2025DR1} are available from the DESI data release (\url{https://data.desi.lbl.gov/doc/releases/dr1/}). The AllWISE \citep{Wright2010} and UKIDSS \citep{Lawrence2007} catalogs are available from the NASA/IPAC Infrared Science Archive and the WFCAM Science Archive, respectively, the unWISE coadds \citep{Lang2014} from \url{https://unwise.me}, and the H-ATLAS maps \citep{Valiante2016,2017ApJS..233...26S} from \url{https://www.h-atlas.org}. The derived data products needed to reproduce the figures (hot-dust covering factors, bin memberships, stacked photometry, composite spectra, and fit results) and the analysis code will be deposited in Zenodo prior to publication.

\begin{acknowledgments}
This work was supported by the National Natural Science Foundation of China
(NSFC; Grant No. 12533006, 12192221 \& 12690064), the National Key R\&D Program of China
(Grant No. 2023YFA1607903), and the Chizhou University High-level Talent
Research Start-up Fund (Grant No. CZ2025YJRC104).
J.-X.W. further acknowledges support from the Guizhou Provincial Major Scientific and Technological Program
(Grant Nos. XKBF (2025)010 and XKBF (2025)011).
L.C.H. acknowledges support from the NSFC (Grant No. 12233001)
and the China Manned Space Program (Grant No. CMS-CSST-2025-A09).
J.-F.W. acknowledges support from the National Key R\&D Program of China
(Grant No. 2023YFA1607904) and the NSFC
(Grant Nos. 12633004 and 12333002).

\end{acknowledgments}

\begin{contribution}
L.W. led the data reduction and analysis, co-led the scientific interpretation and the writing of the manuscript. J.-X.W. conceived the study, led the scientific interpretation, and co-led the writing of the manuscript. J.-L.K. contributed to the reduction and analysis of the DESI spectra. All co-authors commented on the manuscript.

\end{contribution}

\section*{AI usage statement}
AI assistants (Anthropic Claude; DeepSeek; Google Gemini; Moonshot Kimi; OpenAI Codex; xAI Grok) were used to help write and refactor analysis and plotting code, format the LaTeX manuscript, and check the language and the references against NASA ADS. All scientific analysis, results, and interpretation were designed and verified by the authors, who take full responsibility for the content.

\facilities{Sloan, Mayall, Blanco, Bok, WISE, NEOWISE, Herschel(PACS and SPIRE), UKIRT, VLA}

\software{PyQSOFit \citep{Guo2018pyqsofit},
          Astropy \citep{2013A&A...558A..33A,2018AJ....156..123A,2022ApJ...935..167A},
          NumPy \citep{2020Natur.585..357H},
          SciPy \citep{2020NaMet..17..261V},
          Matplotlib \citep{2007CSE.....9...90H},
          pandas \citep{2010scpy.soft.....M},
          emcee \citep{2013PASP..125..306F}}

\appendix
\twocolumngrid
\section{Data and methods}\label{sec:methods}

\subsection{Quasar catalogs and sample selection}\label{sec:sample}

We constructed the quasar samples from the Sloan Digital Sky Survey Data Release 16 quasar catalog (SDSS DR16Q) \citep{Lyke2020}, supplemented with physical properties from \citet{WuShen2022}, and the DESI Data Release 1 AGN/Galaxy Classification value-added catalog\footnote{\url{https://data.desi.lbl.gov/doc/releases/dr1/vac/agngal/}} \citep{DESI2025DR1}. For DESI, we selected 1,388,335 sources classified as \texttt{QSO} in \texttt{SPECTYPE} and with the \texttt{BROAD\_LINE} flag (bit 12 of \texttt{AGN\_MASKBITS}) set. To avoid duplication, we removed DESI sources located within 2~arcsec of an SDSS DR16Q quasar. 
For the DESI quasars, we fitted the DR1 spectra with \texttt{PyQSOFit} \citep{Guo2018pyqsofit} and derived black-hole masses, bolometric luminosities, and continuum luminosities using the same procedure as \citet{WuShen2022} for the SDSS sample.
We assessed the consistency of measurements between SDSS and DESI using 1,207 quasars observed by both surveys within the H-ATLAS footprint and meeting the common selection, matching, and SED-quality criteria described below. The absolute median offsets in $L_{5100}$, hot-dust covering factor, and black hole mass were all below 0.02~dex; accordingly, we applied no empirical cross-calibration.

We applied the same selection criteria to both catalogs, requiring $\log(L_{\rm bol}/{\rm erg\,s^{-1}})>46$ and valid Mg\,{\sc ii}-based black hole mass estimates. The luminosity cut minimizes host-galaxy contamination in the optical--infrared SED \citep{Roseboom2013,Wu2023}. To minimize potential contamination to the optical--infrared SED by nonthermal jet emission, we removed radio-loud quasars using the FIRST-match flag provided in DR16Q for the SDSS sample \citep{Lyke2020} and positional matches to FIRST \citep{Becker1995} within 2~arcsec for the DESI sample. For both samples, we additionally removed sources matched to VLASS within 3~arcsec with ${\rm S/N}\geq5$ \citep{Lacy2020}.

We assembled the optical and mid-infrared photometry using a matching radius of 1~arcsec. For the optical bands, we used SDSS $ugriz$ photometry for the SDSS DR16Q sample and native Legacy Surveys DR9 $grz$ photometry \citep{Dey2019} for the DESI sample. The SED fitting incorporated the corresponding filter transmission curves and Galactic-extinction corrections \citep{Schlegel1998,Cardelli1989}, including the Schlafly--Finkbeiner recalibration for the SDSS photometry \citep{2011ApJ...737..103S}. 

{For both SDSS and DESI quasars, we used WISE W1--W3 unWISE forced photometry from Legacy Surveys DR9 (LS DR9) \citep{Wright2010,Dey2019,Lang2014}. Because the LS DR9 W4 fluxes were systematically higher than the AllWISE measurements, we measured W4 directly from unWISE images at the quasar positions, accounting for {neighboring} sources and tying the flux scale to bright, isolated AllWISE references. We required ${\rm S/N}\geq3$ in both W1 and W2; approximately 99.6\% of the parent quasars satisfied this requirement after the luminosity and redshift cuts. 
W3 and W4 measurements with ${\rm S/N}<3$ or affected by blending were treated as $3\sigma$ upper limits (3.9\% and 63.9\% of the [O~{\sc ii}] parent sample, and 21.7\% and 82.5\% of the far-infrared (FIR) parent sample, for W3 and W4, respectively).}

Two parent samples were constructed from these selections. For the [O~{\sc ii}]-based star-formation analysis, we selected quasars at $0.8<z<1.3$, over which both [Ne~{\sc v}] $\lambda3426$ and [O~{\sc ii}] $\lambda\lambda3726,3729$ are covered. Preselection within this redshift window yielded {27,609 quasars (21,228 SDSS and 6,381 DESI)}. After requiring valid spectral coverage {of the 3000~\AA\ normalization region, the [Ne~{\sc v}] and [O~{\sc ii}] fitting regions, and the associated continuum regions}, as well as acceptable SED-fit quality, we obtained a final [O~{\sc ii}] sample of {25,886 quasars (19,902 SDSS and 5,984 DESI)}. 

For the FIR analysis, we adopted $0.36<z<2.0$ within the Herschel H-ATLAS GAMA 9, 12, and 15 fields or the North Galactic Pole field \citep{Eales2010,Valiante2016,2017ApJS..233...26S}. We used a wider redshift range to obtain a sufficient sample within the smaller H-ATLAS footprint. Preselection yielded {4,405 quasars (2,328 SDSS and 2,077 DESI)}; applying the SED criteria yielded a final H-ATLAS sample of {3,983 quasars (2,099 SDSS and 1,884 DESI)}. The difference in redshift distributions between the FIR and [O~{\sc ii}] samples has been accounted for (Appendix~\ref{sec:redshift-cor}).

\subsection{Optical--infrared SED decomposition and construction of the hot-dust sequence}\label{sec:sed}
\begin{figure}
	\centering
	\includegraphics[width=\columnwidth]{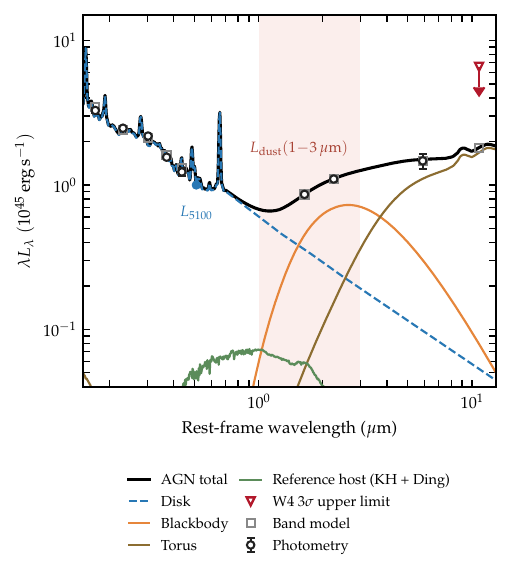}
	\caption{\textbf{Representative optical--infrared SED decomposition.}
	Decomposition of a quasar near the sample median covering factor into an accretion-disk continuum, a hot blackbody, and a dusty-torus template. Open circles show the photometry with $1\sigma$ uncertainties, the downward arrow marks the $3\sigma$ W4 upper limit, and open squares show the bandpass-integrated model predictions. The shaded region marks the rest-frame 1--3~$\mu$m band over which the blackbody and torus components are integrated to obtain $L_{\rm dust(1\text{--}3~\mu{\rm m})}$; $L_{5100}$ is measured from the accretion-disk component. For this example, $\chi^2_{\rm G}=10.02$ for the eight detected bands, and the W4 upper limit enters through the censored likelihood. The green curve is an assumed 2.5-Gyr, solar-metallicity stellar population \citep{BruzualCharlot2003}, normalized with the Kormendy--Ho black-hole--bulge-mass relation \citep{KormendyHo2013} including the redshift evolution of \citet{Ding2020} (Section~\ref{sec:garnbest}), $B/T=1$, and a color-based mass-to-light ratio \citep{Bell2003Stellar}; it is an illustrative reference, not part of the fitted total. A host cold-dust modified-blackbody reference from the corresponding FIR bin falls far below the plotted SED over the displayed wavelength range and is not shown.
    }
	\label{fig:sup_sed_decomposition}
\end{figure}

Following \citet{Roseboom2013}, we modeled the optical+WISE SED of each quasar as the sum of an accretion-disk continuum, blackbody emission from dust at temperatures of 500–2000 K, and one of three CLUMPY dusty-torus templates \citep{2008ApJ...685..160N} listed in Table 2 of \citet{Roseboom2013}. We then attenuated the sum of all three components using an SMC-like extinction curve \citep{Gordon2003}
{and fitted each torus template separately. Detections were described by Gaussian likelihoods, whereas W3 and W4 upper limits were incorporated using the cumulative Gaussian probability of a flux below the $3\sigma$ limit for a given model prediction. We adopted the template and parameters that maximized the combined likelihood.}

From the best-fitting model, we derived $L_{5100}$ from the accretion-disk component and obtained $L_{\rm dust(1\text{--}3~\mu{\rm m})}$ by integrating the dust components, excluding the accretion disk, over rest-frame 1–3 $\mu{\rm m}$. We then defined the hot-dust covering factor as
\begin{equation}
\log {\rm CF}_{\rm hot\mbox{-}dust}
=\log L_{\rm dust(1\text{--}3~\mu{\rm m})}
-\log L_{5100}.
\label{eq:cf_dust}
\end{equation}
We adopted the 1--3~$\mu$m interval because it more directly traces circumnuclear hot-dust emission \citep{Barvainis1987}, whereas longer-wavelength infrared emission can contain a substantial contribution from larger-scale polar dust \citep{2013ApJ...771...87H,2021ApJ...912...91T,Wu2023}. Moreover, over the redshift range of our samples, extending the rest-frame integration to longer wavelengths would rely on WISE W3 and W4, which are substantially shallower than W1 and W2.

We retained successful SED fits with $A_V<0.3$, finite continuum luminosities, and positive dust luminosities. The extinction cut ({which excluded 3.2\% and 3.8\% of successful preselected fits in the [O~{\sc ii}] and FIR samples, respectively}) limits the degeneracy between reddening of the accretion-disk continuum and the inferred hot-dust contribution, which would otherwise make the covering-factor proxy less reliable. Because the SDSS and DESI samples differ in the number of photometric bands and their typical photometric uncertainties, we identified high-$\chi^2$ outliers separately for each survey. For each survey, we excluded fits with $\log_{10}\chi^2\geq m+2s$, where $m$ and $s$ are the median and Gaussian-scaled median absolute deviation of $\log_{10}\chi^2$, respectively, calculated from all successful parent fits with finite, positive $\chi^2$. We also required $\log {\rm CF}_{\rm hot\mbox{-}dust}>-1.2$ in both surveys to exclude fits with negligible dust components. This cut removed {69 [O\,{\sc ii}] quasars (40 SDSS and 29 DESI) and 39 FIR quasars (4 SDSS and 35 DESI)}. We imposed no upper cut at $\mathrm{CF}_{\rm hot\mbox{-}dust}=1$, because this quantity is a luminosity-ratio proxy rather than a geometric covering fraction bounded by unity. 

Observed-frame near-infrared (NIR) photometry is available for only a subset of the quasars. To maintain uniform photometric coverage across the SDSS and DESI samples, we excluded NIR bands from the primary SED fits. To assess the effect of excluding NIR photometry, we selected the {1,328} DESI [O\,{\sc ii}] {sample members with valid measurements in at least one UKIDSS $YJHK$ band} \citep{Lawrence2007}, added those measurements to their primary optical+WISE SED fits, and compared the resulting covering factors with the original estimates.
For the {1,251} sources passing the quality cuts in both fits, including UKIDSS photometry changes $\log {\rm CF}_{\rm hot\mbox{-}dust}$ by a median of only {$+0.021$}~dex (16th--84th percentiles: {$-0.005$} to $+0.066$~dex). Thus, excluding NIR photometry has little effect on the inferred covering factors for this subset.

To assess the sensitivity of the inferred hot-dust covering factors to the adopted torus prescription, we repeated the SED fitting with CAT3D-WIND templates \citep{HonigKishimoto2017}. Unlike our primary CLUMPY-based model, in which an additional hot-blackbody component is included to reproduce the near-infrared excess, CAT3D-WIND does not require this separate component. \citet{Zhuang2018} further found that CAT3D-WIND is favored over CLUMPY in fits to the infrared SEDs of low-redshift PG quasars. We refitted all 25,886 [O\,{\sc ii}] quasars, restricting the viewing inclination to $i\leq45^\circ$ and keeping the photometry, likelihood, and covering-factor definition unchanged. The resulting $\log {\rm CF}_{\rm hot\mbox{-}dust}$ values differ from those of our primary fits by a median of only $+0.0395$~dex (16th--84th percentiles: $+0.019$ to $+0.053$~dex); 99.64\% of the sources differ by less than 0.1~dex, and the two estimates are tightly correlated (Spearman $\rho=0.9955$). The inferred hot-dust sequence is therefore robust to this choice of torus model.

Orientation can introduce additional scatter in the inferred hot-dust covering factor because the optical accretion-disk continuum could be anisotropic, whereas the hot-dust emission is expected to be less strongly orientation dependent. To estimate the magnitude of this effect, we assumed isotropic hot-dust emission and a 5100~\AA\ disk continuum scaling with viewing angle $\theta$ as $\cos\theta\,(1+2\cos\theta)$ \citep{Netzer1987,Stalevski2016}. For sightlines distributed uniformly in solid angle within type~1 cones with half-opening angles of $30^\circ$, $45^\circ$, and $60^\circ$, the corresponding central 68\% half-widths in $\log\mathrm{CF}_{\rm hot\mbox{-}dust}$ are approximately 0.035, 0.083, and 0.16~dex. These values indicate that orientation is expected to introduce only modest scatter in the inferred $\log {\rm CF}_{\rm hot\mbox{-}dust}$ over the plausible type~1 viewing-angle range. Such orientation-induced scatter would slightly dilute the observed trends and cannot naturally account for our findings, as discussed in Section~\ref{sec:discussion}. Because individual viewing angles are not known, no explicit orientation correction is applied.

\begin{figure}
	\centering
	\includegraphics[width=\columnwidth]{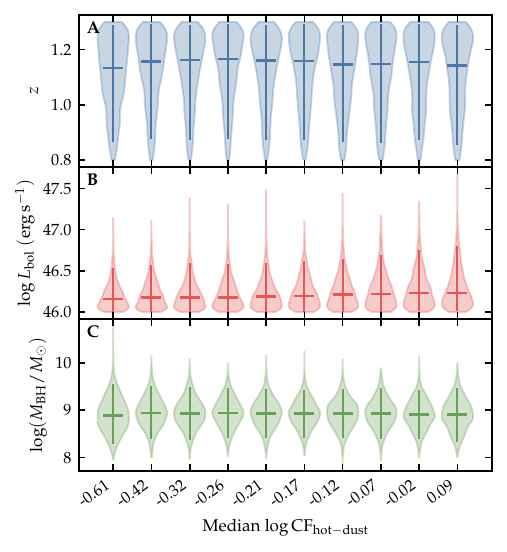}
	\caption{\textbf{Distributions of quasar properties across the hot-dust sequence.}
	Violin plots of (\textbf{A}) redshift $z$, (\textbf{B}) bolometric luminosity $\log L_{\rm bol}$, and (\textbf{C}) Mg\,{\sc ii}-based black-hole mass $\log M_{\rm BH}$ across the hot-dust sequence of the [O\,{\sc ii}] sample. Horizontal bars mark medians; vertical bars enclose the 5th--95th percentiles. Lower tick labels give the {median} $\log{\rm CF}_{\rm hot\mbox{-}dust}$ of each bin.}
	\label{fig:sup_controls}
\end{figure}

The hot-dust covering factor is known to correlate with luminosity, redshift, and black-hole mass \citep{2011ApJ...737L..36M,Roseboom2013,2021ApJ...912...91T,Wu2023,Wu2024}. 
To construct the hot-dust sequence, we therefore fitted $\log {\rm CF}_{\rm hot\mbox{-}dust}$ as a linear function of $\log L_{5100}$, $\log(1+z)$, and $\log M_{\rm BH}$, separately for the [O~{\sc ii}] and H-ATLAS samples. The residual from this fit, denoted $\delta\log {\rm CF}_k$, defines the relative hot-dust coordinate used to rank the quasars. In this fit, $L_{5100}$ is measured from the dereddened disk component and is therefore corrected for the AGN extinction in the SED fit, whereas the spectroscopic $M_{\rm BH}$ is not. Correcting $M_{\rm BH}$ for this extinction ($M_{\rm BH}\propto L_{3000}^{0.62}$; \citealt{2011ApJS..194...45S}) however does not alter the results of this work.
We divided the ranked populations into equal-number bins: 10 for the [O~{\sc ii}] analysis and eight for the FIR sample. The smaller FIR sample was divided into fewer bins to retain sufficient sources per stack; the two independently analyzed samples need not have identical binning. For both samples, the horizontal coordinate in each trend plot is the median $\log {\rm CF}_{\rm hot\mbox{-}dust}$ of each bin. Redshift, luminosity, and black-hole mass remain similar across the hot-dust bins in both samples; Figure~\ref{fig:sup_controls} shows these distributions for the [O~{\sc ii}] sample. A stricter test in which the hot-dust bins are explicitly matched in redshift, bolometric luminosity, and Eddington ratio reduces the available sample size but does not alter the main trends or conclusions.

Our optical+WISE SED fitting of individual quasars does not include host-galaxy starlight or interstellar dust emission. Such components can be modeled explicitly in sufficiently well-sampled multiwavelength SEDs, as demonstrated for low-redshift PG quasars \citep{Shangguan2018}. For our individual quasars, however, the host contribution cannot be constrained reliably: the stellar component is difficult to separate from the luminous quasar continuum, and most sources are not individually detected in the far infrared\footnote{In this work, we stack the FIR imaging data in each hot-dust bin to construct the corresponding quasar FIR SEDs and derive the FIR-based star-formation rates.}. Moreover, because our sample is restricted to luminous quasars, both host starlight and interstellar dust emission are expected to make only minor contributions over the wavelength range used for the individual SED fits. We therefore do not apply a host correction in the SED fitting here. Instead, Figure~\ref{fig:sup_sed_decomposition} illustrates the expected level of stellar contamination for the example quasar using an assumed host spectrum. We further tested whether plausible scatter in host-galaxy starlight could bias the hot-dust ranking or the comparison with the normal-galaxy attenuation relation (see Section~\ref{sec:garnbest}).

\subsection{Composite optical spectra and \texorpdfstring{[O\,{\sc ii}]}{[O II]}-based star-formation rates}\label{sec:oii}

\begin{figure*}
	\centering
	\includegraphics[width=0.8\textwidth]{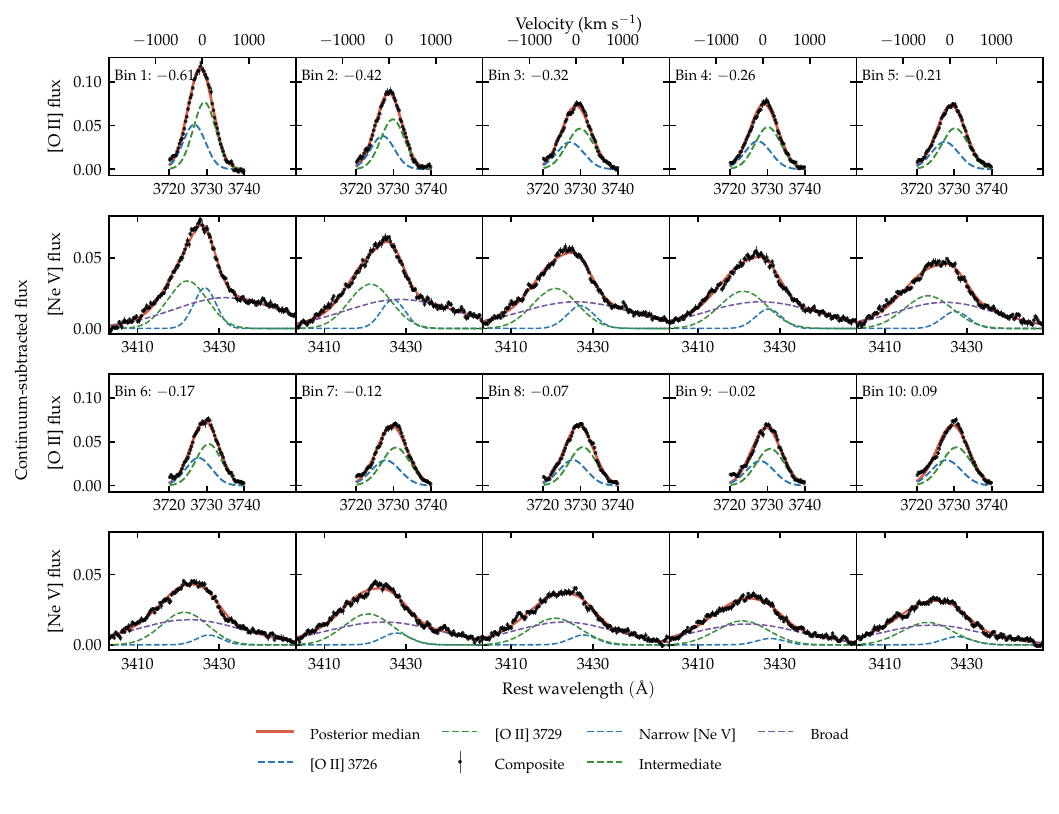}
	\caption{\textbf{[O\,{\sc ii}]/[Ne\,{\sc v}] emission-line decompositions across the hot-dust sequence.}
	Continuum- and Fe\,{\sc ii}-subtracted composite spectra (black points with error bars) and bootstrap-MCMC fits (solid red curves: total model; dashed curves: individual Gaussian components) for [O\,{\sc ii}] and [Ne\,{\sc v}].
    Panel titles indicate the bin number and the median $\log{\rm CF}_{\rm hot\mbox{-}dust}$ for that bin. All [O\,{\sc ii}] panels share a common flux scale, as do all [Ne\,{\sc v}] panels.}
	\label{fig:sup_line_fits}
\end{figure*}

We used processed rest-frame spectra from both SDSS and DESI.
For both surveys, we retained spectra with finite fluxes and positive uncertainties over the rest-frame wavelength range 2220--3830~\AA. We converted the spectra to $\lambda F_\lambda$, interpolated them onto a common linearly spaced grid of 5000 wavelength points, and normalized each spectrum by its mean $\lambda F_\lambda$ within 3000$\pm$10~\AA. In each hot-dust bin, we constructed a median composite at each wavelength.

The observed [O~{\sc ii}] $\lambda3727$ emission in quasars can arise from both star-forming regions and gas photoionized by the active galactic nucleus (AGN) \citep{Ho2005,2006ApJ...642..702K}. Following \citet{Wu2026}, we estimated the AGN contribution using the narrow [Ne~{\sc v}] $\lambda3426$ component that is kinematically matched to [O~{\sc ii}], together with the [O~{\sc ii}]/[Ne~{\sc v}] flux ratio predicted for AGN-photoionized narrow-line-region gas.
To isolate the matched narrow [Ne~{\sc v}] component, we jointly fitted the [O~{\sc ii}] and [Ne~{\sc v}] line profiles in each composite spectrum after subtracting a local power-law continuum and broadened Fe\,{\sc ii} templates \citep{Tsuzuki2006}. The [O~{\sc ii}] doublet components were constrained to have the same width, with their separation fixed at the laboratory value and their amplitude ratio fixed at 1.5. We {modeled} [Ne~{\sc v}] with a narrow component tied to [O~{\sc ii}] in velocity centroid and width, plus two broader Gaussian components (Figure~\ref{fig:sup_line_fits}), which account for [Ne~{\sc v}] emission from gas that contributes little to [O~{\sc ii}] \citep{DeRobertisOsterbrock1984,Wu2026}.
We then estimated the [O~{\sc ii}] flux attributable to star formation as
\begin{equation}
F_{[{\rm O\,II}],\rm SF}
=F_{[{\rm O\,II}]}
-0.5F_{[{\rm Ne\,V}],\rm narrow},
\label{eq:oii_correction}
\end{equation}
where $F_{[{\rm O\,II}]}$ is the total flux of the [O~{\sc ii}] doublet and 0.5 is the AGN [O~{\sc ii}]/[Ne~{\sc v}] flux ratio adopted by \citet{Chen2022}, based on photoionization calculations with the models of \citet{Zhuang2019}. As shown in the robustness tests in Appendix~\ref{sec:robustness}, our key results remain unchanged across a deliberately broad range of ratios, from 0 to 1.5. Dust in or in front of the narrow-line region raises the observed AGN [O~{\sc ii}]/[Ne~{\sc v}] ratio, but only slightly because the two lines are close in wavelength ($[A(3426\,\text{\AA})-A(3727\,\text{\AA})]/A_V=0.07$--0.14 for the Milky Way, Calzetti, and SMC curves; \citealt{Cardelli1989,Calzetti2000,Gordon2003}). Even an attenuation of $A_V=2$~mag toward the narrow-line region, comparable to $A_V^{\rm eff}$ of the star-forming regions in the highest-covering-factor bins, changes the inferred star-forming [O~{\sc ii}] flux by less than 4\%, and raising the ratio to 1.5 would require $A_V\approx8$--17~mag, far more than the nuclear extinction of our quasars ($A_V<0.3$~mag; Appendix~\ref{sec:sed}). 
We estimated the statistical uncertainties in the line fluxes from 1,000 bootstrap resamples of the quasars in each bin, reconstructing and fitting the median composite for each resample.
We finally placed the continuum-normalized line fluxes on an absolute scale using the bin’s median $L_{3000}\equiv\lambda L_\lambda(3000\,\text{\AA})$, and converted to star-formation rates (SFRs) via
\begin{equation}
{\rm SFR}_{[{\rm O\,II}]}
=1.4\times10^{-41}
L_{[{\rm O\,II}],\rm SF}
\quad {\rm M_\odot\,yr^{-1}}
\label{eq:sfr_oii}
\end{equation}
\citep{Kennicutt1998,Kewley2004}, where line luminosity is in ${\rm erg\,s^{-1}}$. No host-galaxy attenuation correction was applied to this estimator.

Fiber-aperture effects may cause the [O\,{\sc ii}]-based SFRs to be underestimated because the spectroscopic fibers do not capture all of the host-galaxy emission. To assess the likely magnitude of this effect, we compared SDSS legacy, BOSS, and DESI composites after matching redshift and optical luminosity, and found slightly stronger AGN-subtracted [O\,{\sc ii}] in the larger-fiber spectra. Interpreting these offsets with a simple S\'ersic aperture-growth model at the typical sample redshift ($z=1.178$) suggests an average missing [O\,{\sc ii}] fraction of approximately 11\% ($\simeq 0.05$ dex) for the full sample. Note that this estimate is only illustrative, because the survey differences may include effects other than aperture size and the spatial profile is not independently constrained. We therefore do not apply an aperture correction to the published [O\,{\sc ii}] measurements. Importantly, the quasars in different hot-dust covering-factor bins are closely matched in redshift, optical luminosity, and black-hole mass, so the physical aperture scale and the main global properties relevant to aperture losses should be broadly comparable across the sequence. Any residual aperture effect is therefore expected to act primarily as a common offset in the [O\,{\sc ii}]-based SFRs rather than to generate the observed covering-factor-dependent trend.

\subsection{Composite infrared SEDs and FIR-based star-formation rates}\label{sec:fir}

\begin{figure*}
	\centering
	\includegraphics[width=0.8\textwidth]{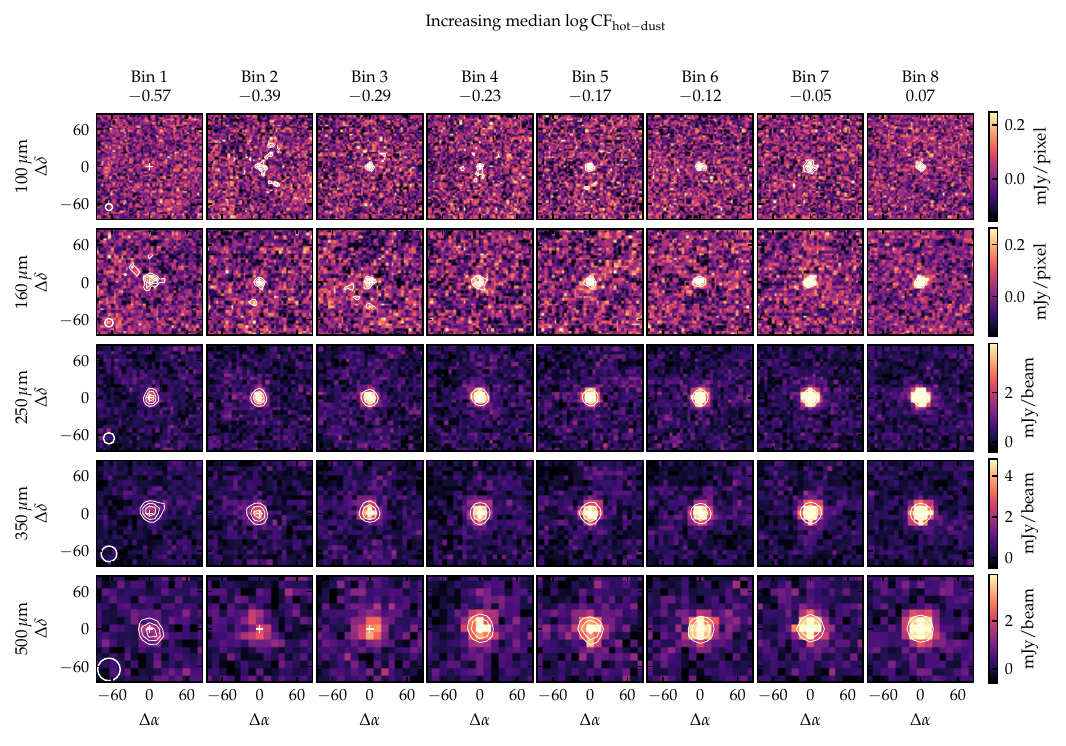}
	\caption{\textbf{Stacked far-infrared images across the hot-dust sequence.}
	Median stacks in the PACS 100 and 160~$\mu$m and SPIRE 250, 350, and 500~$\mu$m bands (rows). Columns progress from the lowest to the highest hot-dust covering factor bin. White contours derived from smoothed images are overlaid on the unsmoothed stacks. Circles in the left column indicate the instrumental beam FWHM. Offsets are in arcseconds.}
	\label{fig:sup_spire_stacks}
\end{figure*}

\begin{figure*}
	\centering
	\includegraphics[width=0.8\textwidth]{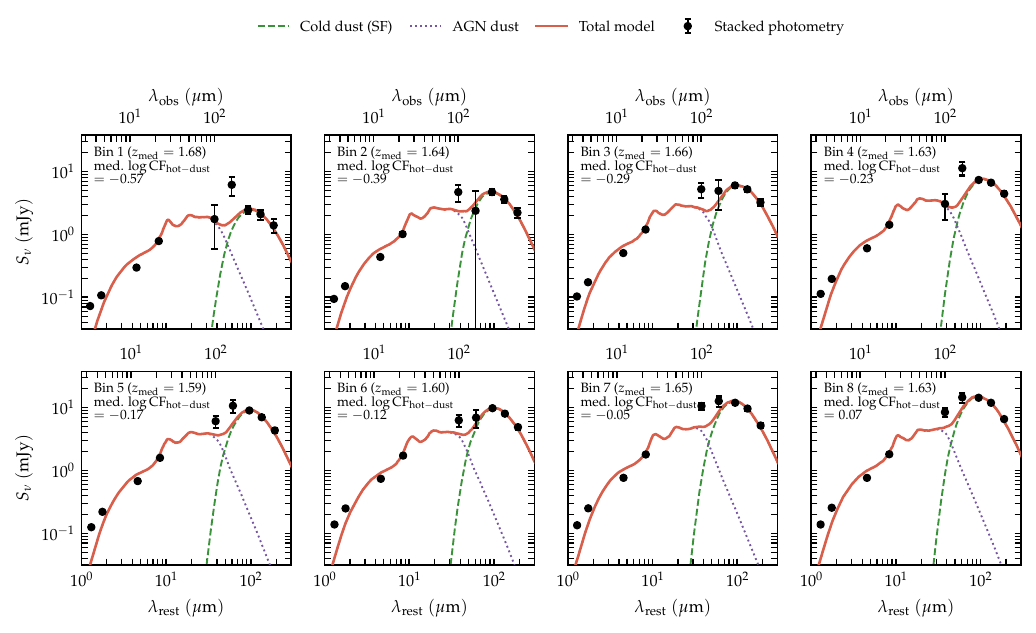}
	\caption{\textbf{Infrared SED decompositions.}
    Composite WISE and H-ATLAS photometry (black points with error bars) and best-fitting models accounting for the redshift distributions of the contributing quasars, plotted against rest-frame wavelength at the median redshift of each bin (bottom axis) and observed-frame wavelength (top axis). Solid red curves show the total model, while green dashed and purple dotted curves show the cold dust heated by star formation (modified blackbody) and the AGN dust component, respectively.
    The W1/W2 residuals may indicate hot-dust emission not fully captured by the adopted AGN template. Omitting W1/W2, either alone or together with W3, changes the cold-dust luminosity attributed to star formation by at most {7.9\% and 6.1\%, respectively}.
	}
	\label{fig:sup_sed_fits}
\end{figure*}

In this section, we describe how we used WISE and Herschel photometry to construct and model observed-frame composite infrared SEDs across the hot-dust sequence and thereby measure the FIR-based star-formation rates.

Because the H-ATLAS maps are too shallow to detect most quasars individually, we constructed a representative infrared SED for each hot-dust bin by consistently median-stacking the catalog flux densities or image cutouts across all WISE and H-ATLAS bands \citep[cf.][]{2017MNRAS.472.2221S}. To prevent differences in apparent quasar brightness from biasing the composite SED, we normalized each measurement before stacking by the quasar bolometric flux, $b_i=L_{{\rm bol},i}/(4\pi D_{L,i}^2)$, and rescaled each resulting stack by the median $b_i$ of its contributing quasars. For images, this operation was applied pixel by pixel. For H-ATLAS \citep{Eales2010,Valiante2016,2017ApJS..233...26S}, we extracted 5-arcmin-square cutouts from the background-subtracted PACS 100 and 160~$\mu$m and SPIRE 250, 350, and 500~$\mu$m maps, excluding cutouts outside the map coverage or those in which more than 50\% of pixels were blank. Following \citet{Valiante2016}, we measured the stacked PACS fluxes using aperture radii of 12 and 22~arcsec, a 35--45~arcsec background annulus, and encircled-energy corrections of 0.705 and 0.796 at 100 and 160~$\mu$m, respectively (Figure~\ref{fig:sup_spire_stacks}). For SPIRE, we fitted each median stack with a fixed instrumental PSF and a constant background.  For WISE W1 and W2, we median-stacked the normalized catalog flux densities. For W3 and W4, we median-stacked normalized unWISE full-depth coadd images \citep{Lang2014} and measured the fluxes using apertures of 8.25 and 16.5~arcsec, respectively, with a 50--70~arcsec background annulus. We placed the W3 and W4 aperture fluxes on the AllWISE scale using band-specific aperture corrections measured from bright, isolated AllWISE reference sources with the same apertures and background annuli. We estimated uncertainties in all bands from 200 bootstrap resamples of the contributing quasars.

We fitted the composite SED in each bin with a modified blackbody (MBB) and an AGN dust template to separate emission from star formation and AGN-heated dust (Figure~\ref{fig:sup_sed_fits}). The MBB represents dust heated by star formation, with free temperature ($10$--$60$~K) and dust mass ($5<\log M_{\rm dust}/M_\odot<11$), a fixed emissivity index of $\beta=2$, and an opacity of $\kappa_{850,\mu{\rm m}}=0.077$~m$^2$~kg$^{-1}$ \citep{Dunne2000}. For the AGN component, we used the first template in Table~2 of \citet{Roseboom2013}, holding its shape fixed while fitting its normalization. { To model the observed-frame composite SED, we calculated the predicted flux in each band for every contributing quasar at its redshift and luminosity distance \citep{Planck2020}, {then applied the same normalization, median, and rescaling as for the data}. We estimated statistical uncertainties from 1,000 Monte Carlo realizations in which the stacked fluxes were perturbed according to their bootstrap errors and the model was refitted using the original errors in the $\chi^2$ calculation.}

We integrated the best-fit cold MBB component over 8--1000~$\mu$m to obtain $L_{\rm IR}$ and converted it to a star-formation rate using the Kennicutt calibration \citep{Kennicutt1998}:
\begin{equation}
 {\rm SFR}_{\rm FIR}=4.5\times10^{-44}L_{\rm IR}
 \quad {\rm M_\odot\,yr^{-1}}
 \label{eq:sfr_fir}
\end{equation}
where $L_{\rm IR}$ is in ${\rm erg\,s^{-1}}$.  AGN heating of dust on galactic scales may contribute to the FIR emission and bias the inferred SFRs high \citep{Symeonidis2016}.
Such contamination is, however, generally expected to be limited \citep{2017ApJ...841...76L}. \citet{Xie2021} found that torus-subtracted total infrared luminosities yield reliable SFRs for low-redshift quasars when compared with independent mid-infrared neon-line diagnostics. Recent spatially resolved ALMA observations further indicate that the FIR emission of luminous quasars is predominantly powered by star formation \citep{Silverman2026,Yue2026}. More importantly for our analysis, even if a residual AGN-heated component is present, it cannot readily account for the observed FIR evolution, because the quasar bolometric luminosities are closely matched across the hot-dust bins.

\begin{figure*}
	\centering
	\includegraphics[width=0.98\textwidth]{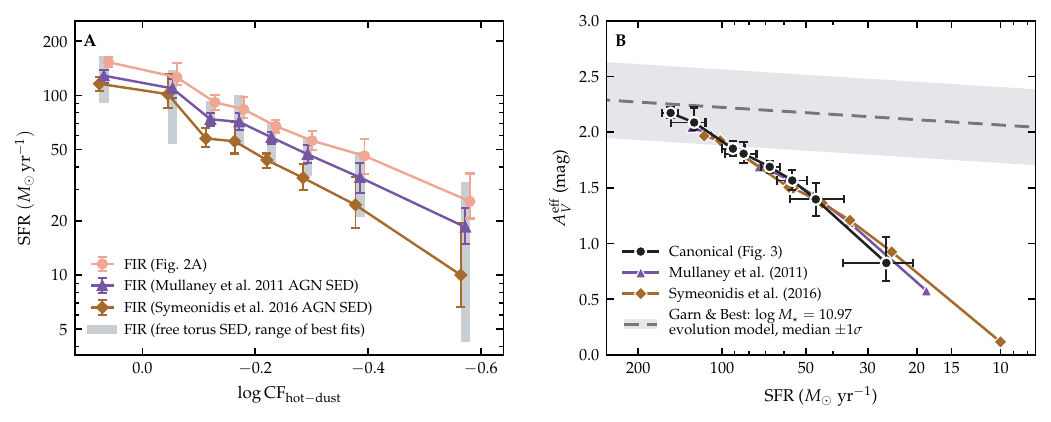}
	\caption{\textbf{Dependence of the FIR SFRs and $A_V^{\rm eff}$ on adopted AGN dust SED.}
	(\textbf{A}) FIR SFRs along the hot-dust sequence obtained with our fiducial AGN dust template (light-red circles), the high-luminosity intrinsic AGN dust SED of \citet{2011MNRAS.414.1082M} (purple triangles), and that of \citet{Symeonidis2016} (brown diamonds). Gray bars indicate the range of best-fit SFRs obtained with all acceptable CLUMPY, SKIRTOR, and CAT3D-WIND templates in each covering-factor bin. All SFRs are corrected for redshift differences (Appendix~\ref{sec:redshift-cor}), and the data points are slightly offset horizontally for clarity.
	(\textbf{B}) $A_V^{\rm eff}$--SFR sequences obtained with the two alternative AGN templates, compared with the fiducial sequence (black circles; Figure~\ref{fig:aoii_sfr_mass_matched}) and the relation for normal galaxies (dashed line and gray band). For clarity, error bars are shown only for the fiducial sequence.}
	\label{fig:agn_sed_test}
\end{figure*}

We also tested the sensitivity of the FIR SFRs, and hence of $A_V^{\rm eff}$, to the adopted AGN SED, using two representative empirical
AGN templates: the widely adopted high-luminosity intrinsic AGN SED
of \citet{2011MNRAS.414.1082M} and that of
\citet{Symeonidis2016}, which incorporates a substantial contribution
from AGN-heated dust on galactic scales.  Both templates yield lower SFRs in all bins, with the largest fractional reductions at low covering factor (Figure~\ref{fig:agn_sed_test}A): the ratio of the SFRs in the highest- and lowest-covering-factor bins increases from 5.9 for our template to 7.0 and 11.6, respectively, and $A_V^{\rm eff}$ decreases accordingly, by up to 0.25 and 0.71~mag in the lowest-covering-factor bin (Figure~\ref{fig:agn_sed_test}B). Both alternatives therefore strengthen the trends in Figure~\ref{fig:host_response}.

To account for possible systematic changes in the AGN dust
SED with hot-dust covering factor, we further allowed the AGN SED to
vary independently across bins. In each bin, we fitted the
stacked photometry with a cold-dust MBB combined with each
template in the CLUMPY
\citep[orientation-averaged;][]{2008ApJ...685..160N},
SKIRTOR \citep{2012MNRAS.420.2756S,Stalevski2016},
and CAT3D-WIND \citep{HonigKishimoto2017} libraries,
restricting the latter two to type~1 inclinations
($i\le40^\circ$ and $i\le45^\circ$, respectively).
We restricted these fits to W3 through 500~$\mu$m, because
W1 and W2 contain substantial contributions from the hottest
dust and the accretion disk, which are modeled separately
in our individual quasar SED fits (Appendix~\ref{sec:sed}).
Excluding W1 and W2 also relaxes the observational constraints
on the AGN dust SED, allowing a wider range of templates
and thus providing a conservative assessment of the impact
of AGN SED variations on the inferred SFRs.

In each bin, we adopted the lowest $\chi^2$ obtained with
the high- and low-luminosity AGN SEDs of
\citet{2011MNRAS.414.1082M} (the best-fitting fixed templates)
as the reference value, $\chi^2_{\rm ref}$.
We retained all models satisfying
$\chi^2\le\chi^2_{\rm ref}+9s^2$,
where $s^2=\chi^2_{\rm ref}/4$ is the reduced $\chi^2$
of the reference fit (seven photometric bands and three
free parameters). This deliberately generous criterion provides a highly
conservative test of the impact of AGN SED variations.
Even with this flexibility, the systematic decline in SFR
with decreasing hot-dust covering factor remains robust
(gray bars in Figure~\ref{fig:agn_sed_test}A).

\subsection{Redshift correction of the FIR star-formation sequence}\label{sec:redshift-cor}

\begin{figure}
	\centering
	\includegraphics[width=\columnwidth]{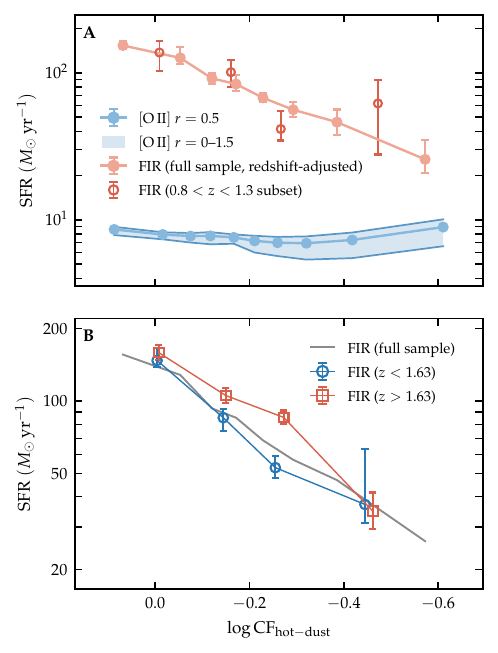}
	\caption{\textbf{Robustness of the SFR evolution along the hot-dust sequence.}
	(\textbf{A}) [O\,{\sc ii}]-based (light-blue circles) and redshift-adjusted FIR-based (light-red circles) SFR sequences, reproduced from Figure~\ref{fig:host_response}A. The light-blue shaded region shows the range obtained by varying the narrow-line subtraction ratio $r$ over $0\text{--}1.5$, compared with the fiducial value $r=0.5$. Open red circles show the FIR measurements obtained by stacking the {733} quasars in the FIR sample that lie within the redshift range of the [O\,{\sc ii}] sample ($0.8<z<1.3$).
	(\textbf{B}) FIR sequences for the subsamples below (blue circles) and above (orange-red squares) the median redshift, {$z=1.63$}, each divided into four hot-dust bins and connected by thin lines. No redshift adjustment is applied to these sequences or to the full-sample sequence shown in light gray. }
	\label{fig:sfr_robustness}
\end{figure}

{ 
To account for the different redshift ranges of the FIR ($0.36<z<2.0$) and [O~{\sc ii}] ($0.8<z<1.3$) samples, we applied a small redshift adjustment to the FIR-based SFRs before comparing them with the [O~{\sc ii}]-based SFRs, as presented in the main text. Here we describe how this adjustment was determined and validated. We repeated the median stacking, SED fitting, and SFR measurements for both the full FIR sample and its subset at $0.8<z<1.3$, {obtaining one representative SFR for each sample}. The representative $\log{\rm SFR}_{\rm FIR}$ of the redshift-matched subset is only 0.008~dex lower than that of the full sample, while their median hot-dust covering factors are nearly identical. We therefore shifted the ${\rm SFR}_{\rm FIR}$--${\rm CF}_{\rm hot\mbox{-}dust}$ relation of the full FIR sample {downward by 0.008~dex} to place it on the normalization appropriate for the redshift range of the [O~{\sc ii}] sample. The relation measured directly from the redshift-matched subset is consistent with this {slightly shifted} relation, but is considerably noisier because of its smaller sample size (Figure~\ref{fig:sfr_robustness}A). This procedure is further supported by dividing the FIR sample into lower- and higher-redshift subsamples: the overall form of the ${\rm SFR}_{\rm FIR}$--${\rm CF}_{\rm hot\mbox{-}dust}$ relation remains similar, with only {a} minor shift in normalization (Figure~\ref{fig:sfr_robustness}B). }

\setcounter{equation}{0}
\section{Robustness of the \texorpdfstring{$A_V^{\rm eff}$}{AV,eff}--SFR evolutionary track}\label{sec:robustness}

\begin{figure*}
	\centering
	\includegraphics[width=0.5\textwidth]{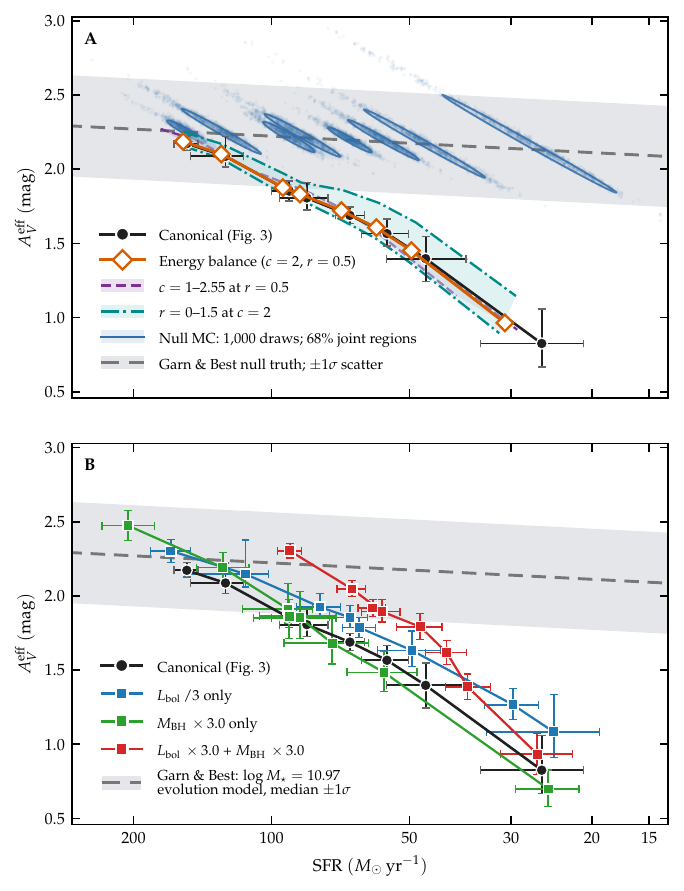}
	\caption{\textbf{Robustness of the inferred $A_V^{\rm eff}$--SFR evolutionary track.}
	{(\textbf{A}) Robustness tests against assumptions in the dust energy-balance correction, the adopted AGN subtraction for [O\,{\sc ii}], and correlated FIR uncertainties. 
    Orange open diamonds show the baseline solution with $c\equiv A_{\rm bol}/A_V=2$ and $r\equiv F_{[{\rm O\,II}],\rm AGN}/F_{[{\rm Ne\,V}],\rm narrow}=0.5$. The translucent purple envelope bounded by dashed curves shows the effect of varying $c$ over $1\text{--}2.55$ at fixed $r=0.5$, while the teal envelope bounded by dash-dotted curves shows the effect of varying $r$ over $0\text{--}1.5$ at fixed $c=2$. Blue clouds and contours show 1,000 Monte Carlo realizations and their 68\% joint regions under the Garn--Best null hypothesis, with the same FIR realization propagated consistently into both the SFR axis and the attenuation calculation (Appendix~\ref{sec:robustness}). 
	(\textbf{B}) Tracks obtained under three alternative sequences in which the mean quasar properties change by a factor of three from the highest- to the lowest-covering-factor bin: declining $L_{\rm bol}$ (blue squares), increasing $M_{\rm BH}$ (green squares), and simultaneous increases in both quantities (red squares). In both panels, black circles show the canonical optically thick sequence (Figure~\ref{fig:aoii_sfr_mass_matched}), in which the quasar properties are approximately matched across the bins.}
    }
	\label{fig:property_evolution}
\end{figure*}

We first tested the sensitivity of the $A_V^{\rm eff}$--SFR evolutionary track in Figure~\ref{fig:aoii_sfr_mass_matched} to the adopted narrow-line-region correction for [O~{\sc ii}] (Equation~\ref{eq:oii_correction}). For comparison, \citet{2018MNRAS.480.5203M} adopted an [O\,{\sc ii}]/[Ne\,{\sc v}] ratio of 1.05. However, varying 
$F_{[{\rm O\,II}],\rm AGN}/F_{[{\rm Ne\,V}],\rm narrow}$ over a deliberately broad range of 0--1.5, around our fiducial value of 0.5, changes the [O~{\sc ii}]-based SFR trend only slightly (Figure~\ref{fig:sfr_robustness}A), leaving the overall $A_V^{\rm eff}$--SFR trajectory essentially unchanged (Figure~\ref{fig:property_evolution}A).
\vspace{0.5\baselineskip}

We further tested whether unmodeled host starlight could bias the hot-dust ranking and thereby introduce an artificial offset from the normal-galaxy attenuation relation. For each quasar, we added host-galaxy stellar emission corresponding to the stellar mass inferred from the Kormendy--Ho relation, including the Ding et al. redshift evolution described above, and introduced a log-normal scatter of 0.25~dex in stellar mass (the 0.29-dex intrinsic scatter in $M_{\rm BH}$ divided by the slope of 1.16). We then perturbed the photometry accordingly, refitted the SEDs, used the refitted $L_{5100}$ consistently in both the covering-factor calculation and the regression, and recomputed $\delta\log{\rm CF}_k$. The added host scatter introduces only a small additional dispersion in the inferred covering factors and has little effect on the bin assignments; for example, approximately 96\% and 88\% of the quasars in the original highest-covering-factor bins of the [O\,{\sc ii}] and FIR samples, respectively, remain in those bins. Moreover, the simulation does not produce a significant artificial correlation between hot-dust covering-factor bin assignment and the simulated input host stellar mass. Consistently, when the Garn--Best reference attenuation is reevaluated using the median simulated input host stellar mass in each re-ranked [O\,{\sc ii}] bin, it changes by only $-0.03$ to $+0.04$~mag, far smaller than the observed $\sim1.3$-mag attenuation deficit (Figure~\ref{fig:aoii_sfr_mass_matched}). Thus, plausible scatter in unmodeled host starlight cannot account for either the hot-dust ranking or the observed departure from the normal-galaxy attenuation relation.

\vspace{0.5\baselineskip}

We next assessed the impact of correlated uncertainties in the $A_V^{\rm eff}$--SFR plane. Because ${\rm SFR}_{\rm FIR}$ enters both axes of the plane, the corresponding errors are intrinsically correlated. We jointly propagated the FIR and [O\,{\sc ii}] uncertainties through 1,000 Monte Carlo realizations, re-interpolating the [O\,{\sc ii}] sequence in each realization and using the same Monte Carlo draw of ${\rm SFR}_{\rm FIR}$ consistently in both the horizontal coordinate and the attenuation calculation. The resulting median $A_V^{\rm eff}$ values differ from the nominal values by only $-0.005$ to $+0.032$~mag.

We further constructed a synthetic [O\,{\sc ii}] sequence that follows the adopted Garn--Best reference exactly before noise is added, while retaining the measured FIR values and the observed fractional [O\,{\sc ii}] uncertainties. We then perturbed both SFR indicators, repeated the interpolation and attenuation calculation, and evaluated the residuals from the reference relation at the perturbed FIR SFRs (blue clouds in Figure~\ref{fig:property_evolution}A). The simulated sequences remain concentrated around the input Garn--Best relation, whereas the observed sequence lies systematically below it and departs progressively farther from the reference toward lower SFR. None of the 1,000 realizations produced a deviation comparable to that observed. Thus, under the adopted reference relation and error model, shared-variable noise alone cannot account for the observed pattern.

Furthermore, the inference of declining attenuation does not rely on the $A_V^{\rm eff}$--SFR correlation itself. The systematic decrease in $A_V^{\rm eff}$ is measured directly along the independently defined hot-dust sequence, while the FIR SFR shows a separate decline along the same sequence.

\vspace{0.5\baselineskip}

We then tested whether the evolutionary track in the $A_V^{\rm eff}$--SFR plane shown in Figure~\ref{fig:aoii_sfr_mass_matched} depends on our matching of quasar properties across the hot-dust sequence. Slow quasar evolution could, in principle, introduce systematic changes in these properties. For example, a declining supply of nuclear fuel as the circumnuclear gas and dust content decreases may gradually reduce $L_{\rm bol}$, whereas black-hole growth could increase $M_{\rm BH}$ and, at a roughly fixed Eddington ratio, $L_{\rm bol}$; if both effects operate simultaneously, the luminosity changes may partially cancel while $M_{\rm BH}$ continues to grow. Observationally, however, such changes are not strongly expected. The hot-dust covering factor shows at most weak dependences on luminosity and Eddington ratio in previous studies \citep{2013MNRAS.430.3445M,2021ApJ...912...91T,Wu2023}, so the observed relations do not suggest {a} substantial decline in either quantity along the hot-dust sequence. Substantial black-hole growth is also difficult to achieve over a limited evolutionary interval. Even under sustained accretion at the Eddington limit, a black hole grows exponentially on the Salpeter timescale of $\sim5\times10^7$ yr for a radiative efficiency of $\eta\sim0.1$; at lower Eddington ratios, the growth time increases approximately as $\lambda_{\rm Edd}^{-1}$. Given the typical Eddington ratio of {$\lambda_{\rm Edd}\sim0.16$} in our sample, an e-folding in black-hole mass would require {$\sim3\times10^8$ yr} of near-continuous accretion, making substantial growth in $M_{\rm BH}$ across the hot-dust sequence difficult to achieve.

Nevertheless, we explicitly tested these possibilities by constructing three alternative sequences from high to low covering factor: (1) $L_{\rm bol}$ decreases by a factor of three (0.48 dex) at approximately fixed $M_{\rm BH}$; (2) $M_{\rm BH}$ increases by a factor of three at approximately fixed $L_{\rm bol}$; and (3) both increase by a factor of three. Redshift was approximately matched in all cases.

For case (2), we started from a property-corrected covering-factor ranking. Following the same procedure used to construct this residual coordinate, we fitted $\log M_{\rm BH}$ as a linear function of {$\log L_{\rm bol}$} and $\log(1+z)$ and denoted the resulting residual as $\delta\log M_{{\rm BH}(k)}$. We then combined $\delta\log M_{{\rm BH}(k)}$ with the previously derived covering-factor residual, $\delta\log {\rm CF}_k$, to define a single ranking variable and divided the quasars into equal-population bins accordingly. We adjusted the relative contributions of the two residuals so that the mean  $\log M_{\rm BH}$ increased by approximately 0.48~dex from the highest- to the lowest-covering-factor bin, while the luminosity and redshift remained approximately matched and the covering-factor sequence was preserved.

For cases (1) and (3), the primary cut at $\log_{10}(L_{\rm bol}/{\rm erg\,s^{-1}})>46$ excludes many of the low-luminosity quasars needed to construct the prescribed luminosity evolution across the sequence, particularly toward the low-covering-factor end in case (1) and the high-covering-factor end in case (3). We therefore extended the sample to $\log_{10}(L_{\rm bol}/{\rm erg\,s^{-1}})>45.5$, while retaining all other selection criteria.
We initially divided each sample into equal-population bins ranked by $\delta\log {\rm CF}_k$. For each evolving quantity, we assigned target bin means uniformly spaced in logarithmic units over a total endpoint difference of $0.48$~dex; quantities intended to remain fixed were assigned the same target mean in every bin. Within each bin, we iteratively trimmed objects from the upper or lower ends of the luminosity, black-hole-mass, and redshift distributions until the corresponding means approached their targets. Because the required degree of trimming differed among bins, the final bins did not contain equal numbers of quasars. 

Across all three alternative sequences, the resulting $A_V^{\rm eff}$--SFR tracks retain the same qualitative evolutionary trend (Figure~\ref{fig:property_evolution}B).
\vspace{0.5\baselineskip}

Finally, we tested whether the systematic decline in attenuation along the hot-dust sequence biases the FIR-based SFR trend. The standard FIR-to-SFR conversion assumes the optically thick limit, in which all bolometric emission from young stars is absorbed and reradiated by dust. As attenuation decreases toward lower hot-dust covering factors, however, a progressively smaller fraction of the stellar emission may be reprocessed into the infrared. The standard conversion could therefore increasingly underestimate the intrinsic SFR and exaggerate its decline along the sequence. We accounted for this effect by imposing dust energy balance \citep{daCunha2008} and jointly solving for the intrinsic SFR and attenuation, $A_V$:
\begin{equation}
\begin{gathered}
4.5\times10^{-44}L_{\rm IR}={\rm SFR}\,f_{\rm abs}(A_V),
\\
1.4\times10^{-41}L_{[{\rm O\,II}],\rm SF}
={\rm SFR}\,10^{-0.4RA_V},
\end{gathered}
\label{eq:ebalance}
\end{equation}
where $R=1.446$ \citep{Calzetti2000} and the absorbed fraction is parameterized as $f_{\rm abs}=1-10^{-0.4cA_V}$. The coefficient $c\equiv A_{\rm bol}/A_V$ exceeds unity because the absorbed stellar emission is weighted toward the ultraviolet, where attenuation is stronger than in the visual. The finding that ultraviolet light contributes approximately 56\% of the absorbed energy in normal star-forming galaxies \citep{Viaene2016} motivates our baseline choice of $c=2$. For the baseline model ($c=2$), the correction is small in high-covering-factor bins. Even in the lowest-covering-factor bin, where the correction is largest, the inferred SFR increases only from {$25.7$ to $31.0\,M_\odot\,{\rm yr}^{-1}$}, while {the attenuation changes from $A_V^{\rm eff}=0.83$ to $A_V=0.96$}. Accounting for incomplete dust absorption therefore does not alter the systematic declines in SFR and attenuation or the growing offset from normal galaxies. This conclusion is insensitive to varying $c$ over the broad range $1\text{--}2.55$ (Figure~\ref{fig:property_evolution}A).

This simplified energy-balance model does not distinguish between birth-cloud and diffuse-ISM dust, nor between [O\,{\sc ii}] emission from classical star-forming regions and diffuse ionized gas. Diffuse dust heated by the interstellar radiation field contributes to both infrared emission and attenuation \citep{daCunha2008}; a decline in this component along the sequence could cause the model to overestimate the decline in intrinsic SFR. However, explaining the observed factor-of-six decrease in $L_{\rm IR}$ solely through the loss of diffuse dust would require it to contribute at least {$\sim83\%$} of the initial FIR luminosity and to disappear entirely by the end of the sequence. Likewise, diffuse ionized gas may contribute to the observed [O\,{\sc ii}] emission \citep{ValeAsari2019}. The star-formation-related [O\,{\sc ii}] emission is ultimately powered by ionizing photons associated with recent star formation, whether emitted in classical H\,{\sc ii} regions or after leaking into the diffuse ionized medium. An effective attenuation therefore remains meaningful for the integrated [O\,{\sc ii}] emission. A substantial bias in its inferred evolution would require the diffuse contribution to increase systematically along the hot-dust sequence; this would imply an increasing leakage of ionizing photons from classical H\,{\sc ii} regions into the diffuse ionized medium, which itself indicates a decline in the effective obscuration of the star-forming regions. These diffuse components therefore complicate the quantitative decomposition of intrinsic star formation and attenuation but are unlikely to alter the qualitative inference that both decline along the hot-dust sequence.

\bibliography{references_ads}{}
\bibliographystyle{aasjournalv7}

\end{document}